\documentclass[aip,jmp,reprint,onecolumn,amsmath,amssymb]{revtex4-1}

\usepackage[utf8]{inputenc}
\usepackage[T1]{fontenc}
\usepackage{mathptmx}
\usepackage{xcolor}
\usepackage{cancel}
\usepackage{varwidth}
\usepackage{placeins}
\usepackage{float}
\usepackage{graphicx}
\allowdisplaybreaks
\definecolor{darkred}{rgb}{0.5,0,0}
\definecolor{gcolor}{rgb}{0.004,0.396,0.741}	% Pantone 300 C in RGB

\usepackage[pdftex,
            colorlinks,
            hyperfootnotes=false,
            pdffitwindow=true,
            plainpages=false,
            pdfpagelabels=true,
            pdfpagemode=UseOutlines,
            pdfpagelayout=TwoPageRight,
            pdftitle={Tracy--Widom Calculus, noncommutative algebra, and Edgeworth expansions for unitary ensembles},
            pdfauthor={Frederik Alexander and Folkmar Bornemann, Technical University of Munich},
            hyperindex,
            setpagesize=false,
            filecolor=purple,
            urlcolor=darkred,
            citecolor=gcolor,
            linkcolor=gcolor]{hyperref}

\newcommand{\cnl}[1]{\cancel{#1}}

\begin{document}

\title{Tracy--Widom calculus, noncommutative algebra, and Edgeworth expansions for unitary ensembles}
\author{Frederik Alexander}
\author{Folkmar Bornemann}
\email{bornemann@tum.de}
\affiliation{$^\text{\rm 1)}$ Technical University of Munich}

\begin{abstract}
In the Tracy--Widom calculus, Fredholm determinants of integrable kernels are naturally studied in two steps. The first expresses their logarithmic derivatives at the endpoints in terms of auxiliary quantities and derives a closed system of differential equations for these quantities. The second integrates this system, using Painlevé theory or other differential-algebraic methods, to obtain explicit representations. Both steps are algebraic in nature, and in this paper we make their algorithmic content explicit. Rather than hard-coding the resulting formulas, we formalize the underlying objects and reduce the derivation of auxiliary equations to two rewriting moves on operator words. We implement the resulting algorithm in SageMath using noncommutative operator algebra; the implementation is provided as supplementary material. As an application, we compute the first three finite\nobreakdash-$N$ correction terms to the bulk scaling limit of the circular unitary ensemble (CUE) and to the hard-edge scaling limit of the Laguerre unitary ensemble (LUE). This extends previous work of the second author on the soft-edge scaling limits of the Gaussian unitary ensemble~(GUE) and the~LUE.
\end{abstract}

\maketitle
\raggedbottom
\setlength{\parskip}{0.5\baselineskip plus 2pt}

\section{Introduction}

\subsection{GUE at the soft edge as a template: from Tracy--Widom calculus to Edgeworth expansions}

We set the stage by recalling the role of Tracy--Widom calculus in the study of the soft-edge scaling limit of the Gaussian unitary ensemble (GUE).
Let $k_N(\xi,\eta)$ denote the kernel of the GUE of size $N$ and write $K_N$ for the induced integral operator, so that 
\[
\mathbb{P}\bigl(\text{rescaled largest level } \leq s \bigr) = \det(I-K_N)\big|_{L^2(s,\infty)}. 
\]
In the rescaling of the soft-edge scaling limit $N\to\infty$,\cite{MR1236195} $k_N$ converges to the Airy kernel 
\[
k(\xi,\eta) = \frac{\operatorname{Ai}(\xi)\operatorname{Ai}'(\eta)-\operatorname{Ai}'(\xi)\operatorname{Ai}(\eta)}{\xi-\eta}
\]
with integral operator $K$. The convergence can be lifted to the Fredholm determinants\cite[Sec.~2]{bornemann2024lis} 
\[
F_N(s) = \det(I-K_N)\big|_{L^2(s,\infty)} \to F(s) = \det(I-K)\big|_{L^2(s,\infty)}.
\]
Using operator theoretic arguments, Tracy and Widom\cite{tracy1994airy} succeeded in representing $F(s)$ in terms of the Painlevé II equation:
\begin{itemize}
\item In a first step, they related the logarithmic derivative $\sigma = F'/F$
to the auxiliaries
\begin{gather*}
Q(s;x) = ((I-K)^{-1}|_{L^2(s,\infty)}\operatorname{Ai})(x), \quad q(s) = Q(s;s),\\
P(s;x) = ((I-K)^{-1}|_{L^2(s,\infty)}\operatorname{Ai}')(x), \quad p(s) = P(s;s),\\
u_k(s) = \int_s^\infty Q(s;x)  x^k \operatorname{Ai}(x) \,dx, \quad w_k(s) = \int_s^\infty P(s;x)  x^k \operatorname{Ai}'(x) \,dx,\\
v_k(s) = \int_s^\infty Q(s;x)  x^k \operatorname{Ai}'(x) \,dx,
\end{gather*}
 establishing that $\sigma = p^2-sq^2-2u_0pq+2v_0q^2$ and getting the closed system of four ODEs
\begin{equation}\label{eq:TWAiry}
q' = p - q u_0,\quad p'=s q + p u_0 - 2 q v_0, \quad u_0' = -q^2, \quad v_0' = -p q.
\end{equation}
Hence, for this step, only the four auxiliaries $q$, $p$, $u_0$, and $v_0$ are needed.
\item In a second step, they used first integrals to integrate this system of ODEs by deriving
\[
(\sigma'')^2 + 4\sigma'((\sigma')^2 - s \sigma' + \sigma) = 0,
\]
which is a rescaled version of the Jimbo--Miwa--Okamoto form of Painlevé II.\cite{MR625446,MR596006}
\end{itemize}
Both steps are algebraic in nature, and we will formalize the first as the main algorithm (Sec.~\ref{sec:algo}) of this paper. Though the second step has frequently been carried out less systematically,\cite{MR1253763,tracywidom1994bessel,tracy1994fredholm} using some case-by-case ad hoc arguments,
it can also be approached purely algorithmically (see App.~\ref{app:painleve}).

In studying the Edgeworth expansion of the GUE limit law at the soft edge, Choup\cite[Thm.~1.4]{MR2233711} used Tracy--Widom auxiliaries and obtained, for $c_G=0$ in his notation,
\begin{align}
F_N(s) &= F(s) + G_1(s) N^{-2/3} + O(N^{-1}),\notag\\
G_1 &= -\frac{F}{20}\big(2w_1 - 3u_2 +3 v_0 + u_1 v_0 - u_0 v_1 + u_0v_0^2 -u_0^2 w_0\big).\label{eq:G1Choup}
\end{align}
Here, the set of auxiliaries needed to express the result has grown to nine functions,
\begin{equation}\label{eq:ChoupAux}
q, \; p, \; u_0,\;  v_0,\;  w_0,\;  u_1,\;  v_1,\;  w_1,\;  u_2.
\end{equation}
Again, these embed into a finite list of auxiliaries which satisfy a closed system of ODEs. In fact, the main algorithm, started with just $u_2$ and $w_1$, generates the other seven functions automatically and yields the closed system obtained from adding the following equations to \eqref{eq:TWAiry}; see Sec.~\ref{sec:airy}:
\begin{equation}\label{eq:ChoupODE}
\begin{gathered}
 w_0'=-p^2, \quad
 u_1'=-sq^2-u_0pq+v_0q^2, \quad v_1'=-spq-v_0pq+w_0q^2, \\
 w_1'=-sp^2-v_0p^2+w_0pq, \quad u_2'=-s^2q^2-su_0pq+sv_0q^2-v_0^2q^2+u_0w_0q^2-u_1pq+v_1q^2 .
\end{gathered}
\end{equation}
Building on ideas of Shinault and Tracy,\cite{shinaulttracy2011} Bornemann\cite{bornemann2025softedge}
simplified \eqref{eq:G1Choup} to the expression
\[
G_1= \frac{s^2}{20} F' - \frac{3}{40} F''.
\]
Extending this approach, he could prove by explicit computations that, up to at least the prescribed order $L=10$,\cite[Thm.~2.1]{bornemann2025softedge}  
\[
F_N(s) = F(s) + \sum_{j=1}^{L} h^{j}\,G_j(s) + h^{L+1} O(e^{-2s}), \qquad h = N^{-2/3},
\]
with the expansion terms having the \textbf{F-form}
\[
G_j(s) = \sum_{k=1}^{2j} c_{jk}(s)\,F^{(k)}(s),\quad c_{jk}\in \mathbb F[s].
\]
Here, the field of coefficients is simply $\mathbb F = \mathbb Q$.
This calculation systematically uses differential recursions for a set of Tracy--Widom auxiliaries which is equivalent to the $u_k,v_k,w_k$. Bornemann showed that the same structure holds for the Edgeworth expansions of the limit laws of the Laguerre unitary ensemble (LUE) at the soft edge and for the hard-to-soft edge transition from LUE to GUE.\cite{bornemann2024lis,bornemann2025softedge} In the LUE case, the field $\mathbb{F}$ for the polynomial coefficients is obtained by adjoining a certain encoding of the Laguerre parameter to $\mathbb{Q}$.

\subsection{Purpose and scope of the paper}

This paper makes the algorithmic content of the Tracy--Widom calculus explicit. By formalizing the underlying general objects, the introduction of Tracy--Widom auxiliaries during the computation of, say, a concrete expansion term~$G_j$ becomes transparent. This allows us to generalize the F-form representation of expansion terms to the circular unitary ensemble (CUE) in the bulk scaling limit and to the LUE in the hard-edge scaling limit.

\begin{itemize} 
\item In Sec.~\ref{sec:TWaux}, we discuss how Tracy--Widom auxiliaries are generated (a) by an F-form ansatz for the expansion terms of an Edgeworth expansion and (b) by the logarithmic derivative of the limit law for integrable kernels. The F-form ansatz leads to an overdetermined linear system over $\mathbb F(s)$, which is solved by factoring out the algebraic dependencies introduced by first integrals. Finally, the objects of the Tracy--Widom calculus are expressed in terms of operator~words.
\item In Sec.~\ref{sec:algo}, the main algorithm is given. We define an equivalence class of operator words by two classes of moves: derivatives to the right and multiplication by an integration variable (slot variable) $x$ to the left. These moves allow us to remove derivatives and the slot variable from operator words at the cost of introducing new auxiliaries when evaluating commutators.
Applying this to the derivatives of a given set of auxiliaries, adding newly generated auxiliaries until stabilization, yields a closed system of differential equations.
\item In Sec.~\ref{sec:implementation}, we point to the implementation of the algorithm in the supplementary material in SageMath\cite{sagemath} and apply it, as an example, to the set \eqref{eq:ChoupAux} of auxiliaries of the Airy kernel.
\item In Sec.~\ref{sec:applications}, we apply the algorithm to obtain the F-form of the first three expansion terms of the CUE in the bulk and the LUE at the hard edge.
\item In App.~\ref{app:painleve}, we sketch, for the Airy, Bessel, and sine kernels, how the algorithm can be used to systematically integrate the logarithmic derivative of the Fredholm determinant in terms of the Jimbo--Miwa--Okamoto sigma form of the Painlevé equations II, III$'$, and V.
\end{itemize}

In this paper, we focus on the algebraic, algorithmic aspects of the Tracy--Widom calculus. That is to say, we are not addressing subtle analytical issues like trace-class estimates and uniformity. These require some care, and we refer to the discussion in Widom\cite{MR2858437}, Johnstone and collaborators\cite{MR2485010,MR3025686}, and Bornemann\cite[Sec.~2]{bornemann2024lis}.

We refrain from comprehensively surveying other approaches to finite-size corrections and error estimates in the literature. Such surveys can be found in the previous works of Bornemann\cite{bornemann2024lis,bornemann2025softedge,bornemann2026generating} and of Forrester and collaborators\cite{forrestershen2026bulk,forresterrahmanshen2026edge,forresterrahmanshen2026hard}, the latter addressing the first correction term of the bulk of the CUE and the hard edge of the LUE via perturbation of differential equations.

\section{Tracy--Widom auxiliaries, first integrals, and operator words}\label{sec:TWaux}

\subsection{Asymptotic expansions and Tracy--Widom auxiliaries}\label{sec:expansions}

Let $k_N(\xi,\eta)$ be the kernel of a determinantal point process, such as the eigenvalue process of a classical unitary ensemble of size $N$. Define the induced integral operator and cut-off projection
\[
 K_Nf:=\int_{\mathcal D} k_N(\cdot,\eta)\,f(\eta)\,d\eta,
 \qquad
 P_Jf:=\mathbf 1_J\,f,
\]
where
\[
 J=J(s)\subseteq\mathcal D,\qquad\text{e.g.,}\quad J=(0,s),\ (-s,s),\ (s,\infty),\ (-\infty,-s)\cup(s,\infty),
\]
and $\mathcal D\subseteq\mathbb R$ is the ambient domain of the point process, e.g., $\mathcal D=(0,\infty)$ for the LUE. Operators act on functions on $\mathcal D$, and $P_J$ carries the dependence on the subinterval $J$. Fredholm determinants, traces and trace norms are those of the restrictions to $L^2(J)$. E.g., we write
\[
 \det(I-zK_NP_J)=\det(I-zP_JK_NP_J)=\det(I-zK_N)\big|_{L^2(J)}.
\]
The generating function of the counting statistics in $J$ is the Fredholm determinant\cite[Sec.~1.1 and Eq.~(2.1)]{bornemann2026generating}
\[
 F_N(s;z):=\det(I-zK_NP_J),
 \qquad
 F_N(s;1)=\mathbb{P}\bigl(\text{no rescaled level in } J(s)\bigr),
\]
where the dummy generating function variable $z$ has a probabilistic meaning when $0\leq z\leq 1$.
After a suitable rescaling, $k_N$ converges to a limit kernel $k$ with integral operator $K$. Then\cite{bornemann2016scaling}
\[
 F_N(s;z)\to F(s;z):=\det(I-zKP_J)\qquad(N\to\infty).
\]

As in Ref.~\onlinecite[Sec.~1.3]{bornemann2025softedge} for the soft edge and Ref.~\onlinecite[Eqs.~(4)--(5)]{bornemann2016hardedge} for the hard edge, we expand in a variable $h$, typically a negative power of $N$, so that $h\to0$ as $N\to\infty$. We assume that, for some truncation order $L$, in trace norm,
\begin{equation}\label{eq:KNexp}
 K_NP_J = KP_J + \sum_{j=1}^{L} h^{j}\,\Delta K_jP_J + O(h^{L+1})\qquad(h\to0),
\end{equation}
with corrections of \emph{finite rank}: the kernel $\Delta k_j$ of $\Delta K_j$ is
\[
 \Delta k_j(\xi,\eta)=\sum_{\rho\in R_j} f_\rho(\xi)\,g_\rho(\eta),\qquad R_j\ \text{a finite set of labels}.
\]
This applies to the kernel expansion in Refs.~\onlinecite{bornemann2024lis,bornemann2025softedge}, addressing the hard-to-soft edge transition and GUE/LUE at the soft edge, as well as to those addressing CUE in the bulk and LUE at the hard edge in Sec.~\ref{sec:applications}. 
The expansion \eqref{eq:KNexp} lifts to the determinant,\cite[Sec.~2.3]{bornemann2024lis} 
\[
 F_N(s;z) = F(s;z) + \sum_{j=1}^{L} h^{j}\,G_j(s;z) + O(h^{L+1}).
\]
We call this an \textbf{Edgeworth expansion} of $F_N$ about its limit $F$. Our goal is to compute the correction terms $G_j$ with the algorithmic approach of this paper. We absorb $z$ into $K_N$, $K$ and $\Delta K_j$ and suppress it
in the notation. The auxiliary equations are unchanged
(Sec.~\ref{sec:integrable}), but their boundary data may depend on $z$.

Assume $F(s;z)\ne 0$. Following Ref.~\onlinecite[Sec.~2.3]{bornemann2024lis}, we put
\[
 S:=(I-KP_J)^{-1},\qquad E_j:=S\,\Delta K_jP_J,\qquad E:=\sum_{j=1}^{L}h^jE_j .
\]
Factoring out $I-KP_J$ in the expansion of $K_NP_J$ gives
\[
 I-K_NP_J=(I-KP_J)(I-E)+O(h^{L+1}).
\]
Taking determinants, and dividing by $F$, we get, with $d_j:=G_j/F$,
\[
 \frac{F_N}{F}=\det(I-E)+O(h^{L+1})=1+\sum_{j=1}^{L}h^j d_j+O(h^{L+1}).
\]
By Plemelj's formula,\cite[Eq.~(2.9)]{bornemann2024lis}
\[
 \det(I-E)=\exp\Bigl(-\sum_{n\ge1}\frac1n\operatorname{tr}E^n\Bigr).
\]
Expanding in $h$, each $d_j$ is a polynomial in traces of products of $E_1,\ldots,E_j$. The first two are\cite[Eqs.~(2.10a) and (2.10b)]{bornemann2024lis}
\[
 d_1=-\operatorname{tr}E_1,
 \qquad
 d_2=\tfrac12\bigl(\operatorname{tr}E_1\bigr)^2-\tfrac12\operatorname{tr}E_1^2-\operatorname{tr}E_2 .
\]
Because of the finite-rank structure of the kernel corrections, the traces are built from the quantities
\[
 u_{\rho\sigma}:=\int_J g_\rho(x)\,(Sf_\sigma)(x)\,dx .
\]
We call them \textbf{pairings}, the first type of Tracy--Widom auxiliaries in this paper. The kernel of $E_j$ is
\[
 \sum_{\rho\in R_j}(Sf_\rho)(\xi)\,g_\rho(\eta)\,\mathbf 1_J(\eta),
\]
so by cyclicity of the trace
\[
 \operatorname{tr}(E_{j_1}\cdots E_{j_\ell})
 =\sum_{\rho_1\in R_{j_1}}\!\!\cdots\!\sum_{\rho_\ell\in R_{j_\ell}}
 u_{\rho_1\rho_2}\,u_{\rho_2\rho_3}\cdots u_{\rho_\ell\rho_1}.
\]
In particular,
\[
 d_1=-\sum_{\rho\in R_1}u_{\rho\rho},
 \qquad
 d_2=\frac12\Bigl(\sum_{\rho\in R_1}u_{\rho\rho}\Bigr)^2-\frac12\sum_{\rho,\sigma\in R_1}u_{\rho\sigma}\,u_{\sigma\rho}-\sum_{\rho\in R_2}u_{\rho\rho}.
\]

\subsection{Integrable kernels and the logarithmic derivative of the Fredholm determinant}\label{sec:integrable}

Let $\phi=(\phi_1,\ldots,\phi_d)^{\mathsf T}$, $m(\xi)$ a nonzero scalar polynomial, $A(\xi)$ a $d\times d$ matrix polynomial and $C$ a constant $d\times d$ matrix. We assume throughout that $k$ is \textbf{integrable},\cite{MR1365352,MR1730504}
\[
 k(\xi,\eta) = \frac{\phi(\xi)^{\mathsf T} C^{\mathsf T} \phi(\eta)}{\xi-\eta},
 \qquad m\phi' = A\phi,
 \qquad A^{\mathsf T}C + CA = 0,
 \qquad C^{\mathsf T} = -C,
\]
for all $\xi,\eta\in\mathcal D$. Hence, $x^{\mathsf T}  C^{\mathsf T} y$ is a presymplectic form and $A$ is a Hamiltonian matrix with respect to that form. In Sec.~\ref{sec:commutators} we use this Hamiltonian structure and the polynomial dependence of $m$ and $A$ on $x$ to obtain \eqref{eq:DxK}. The kernel may depend on parameters $\gamma=(\gamma_1,\ldots,\gamma_p)$, e.g., $\gamma=\pi$ for the~CUE and $\gamma=\alpha$ for the LUE at the hard edge. The coefficients of $m$, $A$ and $C$ lie in $\mathbb F:=\mathbb Q(\gamma)$. 

We work with components, indexed by $\mu,\nu,\lambda,\kappa$. Using \textbf{Einstein's summation convention}, repeated indices are summed:
\[
 C_{\mu\nu}\,\phi_\nu(\xi)\,\phi_\mu(\eta)=\phi(\xi)^{\mathsf T}C^{\mathsf T}\phi(\eta).
\]

The generating function needs the kernel $zk$. Since
\[
 zk(\xi,\eta)=\frac{\bigl(\sqrt z\,\phi(\xi)\bigr)^{\mathsf T}C^{\mathsf T}\bigl(\sqrt z\,\phi(\eta)\bigr)}{\xi-\eta},
\]
it is integrable with $\sqrt z\,\phi$ and the same $m$, $A$ and $C$. The algorithm below treats $\phi$ as a formal symbol and uses only $m$, $A$ and $C$, so replacing $\phi$ by $\sqrt z\,\phi$ leaves the computation unchanged.

Its et al.\cite[p.~1013]{its1990differential} showed that integral operators are closed under multiplication and the resolvent of an integrable operator is again integrable. Taking, for example, $J=(s,\infty)$, a second type of Tracy--Widom auxiliaries are the \textbf{endpoint values}
\[
 q_\nu(s):=(S\phi_\nu)(x;s)\big|_{x=s}=:(S\phi_\nu)(s),
\]
where the second argument $s$ records that $S=(I-KP_J)^{-1}$ depends on the endpoint through $P_J$.
Tracy and Widom observed\cite[Eqs.~(1.3) and (1.7b)]{tracy1994fredholm} that the logarithmic derivative of the Fredholm determinant is built from the endpoint values. In terms of the \textbf{scaled derivative}
\[
 D_s:=m(s)\,\frac{d}{ds},
\]
we have
\begin{equation}\label{eq:twlogder}
 \frac{D_sF}{F}=m(s)\,(SK)(s,s)=C_{\mu\nu}\,\bigl(D_sq_\nu(s)\bigr)\,q_\mu(s).
\end{equation}

\subsection{The F-form ansatz}\label{sec:fform}

Following Ref.~\onlinecite[App.~B.1]{bornemann2024lis}, which builds on Shinault and Tracy,\cite[p.~68]{shinaulttracy2011} we make the \textbf{F-form ansatz}
\[
 G_j(s) = \sum_{k=0}^{n_j} c_{jk}(s)\,D_s^kF(s),
 \qquad\text{equivalently}\qquad
 d_j(s) = \sum_{k=0}^{n_j} c_{jk}(s)\,\frac{D_s^kF(s)}{F(s)},
\]
with coefficients $c_{jk}$ in the field $\mathbb{F}(s)$ of rational functions in $s$ over $\mathbb F$.  In Secs.~\ref{sec:cue} and~\ref{sec:lue} we verify that the same $c_{jk}$ apply to $F(s;z)$, as at the soft edge.\cite[Eq.~(1.3b)]{bornemann2026generating} Following Bornemann's linear form hypothesis,\cite[Sec.~4.3]{bornemann2025softedge} we take $n_j=2j$. That such coefficients exist is an observation in the known cases, such as the soft edge of the GUE and the LUE.\cite[Eqs.~(1.10b) and (1.12b)]{bornemann2025softedge}

The $D_s^kF/F$ can be written recursively in terms of the logarithmic derivative $D_sF/F$:
\begin{equation}\label{eq:recDF}
 \frac{D_s^{k+1}F}{F} = D_s\Bigl(\frac{D_s^kF}{F}\Bigr) + \frac{D_sF}{F}\,\frac{D_s^kF}{F}.
\end{equation}
By this recursion and \eqref{eq:twlogder}, each $D_s^kF/F$ is a polynomial in $q_\nu,D_sq_\nu,D_s^2q_\nu,\ldots$ over $\mathbb F(s)$, and the ansatz becomes an identity between Tracy--Widom auxiliaries over $\mathbb{F}(s)$:
\begin{equation}\label{eq:identity}
 \underbrace{d_j}_{\makebox[0pt]{$\scriptstyle\substack{\text{polynomial}\\ \text{in } u_{\rho\sigma}}$}}
 \;=\;
 \sum_{k=0}^{n_j} c_{jk}\,\underbrace{\frac{D_s^kF}{F}}_{\makebox[0pt]{$\scriptstyle\substack{\text{polynomial in}\\ q_\nu,\, D_sq_\nu,\, D_s^2q_\nu,\,\ldots}$}}.
\end{equation}
\subsection{The F-form ansatz as linear algebra}\label{sec:linalg}

Let us put the identity \eqref{eq:identity} into linear algebra. \emph{Assume for the moment} that the auxiliaries form a \textbf{closed system}: enumerated as $Y_1(s),\ldots,Y_M(s)$, among them the $q_\nu$ and the $u_{\rho\sigma}$, they satisfy
\begin{equation}\label{eq:system}
 D_sY_\ell(s)=P_\ell\bigl(s,Y(s)\bigr),\qquad P_\ell\in\mathbb{F}(s)[y]:=\mathbb{F}(s)[y_1,\ldots,y_M]\qquad(\ell=1,\ldots,M),
\end{equation}
where $y_1,\ldots,y_M$ are indeterminates. We factor \eqref{eq:identity} through the \textbf{evaluation}. For $H\in\mathbb F(s)[y]$, let
\[
 \operatorname{ev}(H):=H\bigl(s,Y(s)\bigr).
\]
Let $D_s$ be the $\mathbb F$-linear derivation of $\mathbb{F}(s)[y]$ that acts on $\mathbb{F}(s)$ as $m(s)\,d/ds$ and maps $y_\ell$ to $P_\ell$.

This derivation lets us differentiate polynomials instead of functions. By the chain rule and \eqref{eq:system},
\begin{equation}\label{eq:evcommute}
 \operatorname{ev}(D_sH)=D_s\operatorname{ev}(H).
\end{equation}
Using the recursion \eqref{eq:recDF} for $D_s^kF/F$ and \eqref{eq:evcommute}, we rewrite both sides of \eqref{eq:identity} in the auxiliaries, using the multi-index notation $y^e:=y_1^{e_1}\cdots y_M^{e_M}$ for monomials:
\[
\begin{aligned}
 d_j&=\operatorname{ev}(b_j), &\qquad b_j&=:\sum_e b_{je}\,y^e &&(\text{Sec.~\ref{sec:expansions}}),\\
 \frac{D_s^kF}{F}&=\operatorname{ev}(t_k), & t_k&=:\sum_e t_{ke}\,y^e &&(t_0:=1,\ t_{k+1}:=D_st_k+t_1t_k),
\end{aligned}
\]
with $t_1$ from \eqref{eq:twlogder}, where $D_sq_\nu$ is replaced by its $P_\ell$. Since $\operatorname{ev}$ is $\mathbb F(s)$-linear,
\[
 \eqref{eq:identity}\iff\operatorname{ev}(R_j)=0,\qquad R_j:=\sum_{k=0}^{n_j}c_{jk}\,t_k-b_j=\sum_e\Bigl(\sum_{k=0}^{n_j}t_{ke}\,c_{jk}-b_{je}\Bigr)y^e\in\mathbb{F}(s)[y].
\]
Comparing the coefficients of $y^e$ in $R_j=0$ gives the linear system
\begin{equation}\label{eq:ansatz}
 \begin{pmatrix}
  \vdots & & \vdots\\
  t_{0e} & \cdots & t_{n_je}\\
  \vdots & & \vdots
 \end{pmatrix}
 \begin{pmatrix}c_{j0}\\ \vdots\\ c_{jn_j}\end{pmatrix}
 =
 \begin{pmatrix}\vdots\\ b_{je}\\ \vdots\end{pmatrix}
\end{equation}
over $\mathbb{F}(s)$, with one row per monomial $y^e$ that occurs and one column per $D_s^kF/F$.

However, in our examples the auxiliaries are \textbf{algebraically dependent}, that is, $\operatorname{ev}$ is not injective: there are \textbf{relations} $H\in\mathbb F(s)[y]$, $H\ne0$, with $\operatorname{ev}(H)=0$. So \eqref{eq:ansatz} need not be solvable even if \eqref{eq:identity} holds, e.g., for the CUE (Sec.~\ref{sec:cue}). Given relations $H_1,\ldots,H_r$, we solve instead
\begin{equation}\label{eq:modsystem}
 R_j\equiv0\pmod{H_1,\ldots,H_r}.
\end{equation}
In Sec.~\ref{sec:relations}, we find the relations as first integrals.

\subsection{Relations and first integrals}\label{sec:relations}

The relations lie in the \textbf{vanishing ideal} of the \textbf{orbit} $\{(s,Y(s))\}$,\cite[Chap.~4, \S4, p.~201; cf.~Chap.~7, \S4, Def.~6 and Prop.~7]{coxlittleoshea2025}
\[
 \mathfrak p:=\ker\operatorname{ev}=\bigl\{H\in\mathbb{F}(s)[y]:\ \operatorname{ev}(H)=0\bigr\}.
\]
In practice we know only the ideal generated by the relations found so far,
\[
 \mathfrak a:=(H_1,\ldots,H_r)\subseteq\mathfrak p,\qquad\text{initially }\mathfrak a=0.
\]
In this notation,
\[
 \eqref{eq:ansatz}\iff R_j=0,\qquad \eqref{eq:modsystem}\iff R_j\in\mathfrak a,\qquad \eqref{eq:identity}\iff R_j\in\mathfrak p .
\]
Since $0\subseteq\mathfrak a\subseteq\mathfrak p$,
\[
 \eqref{eq:ansatz}\ \Longrightarrow\ \eqref{eq:modsystem}\ \Longrightarrow\ \eqref{eq:identity}.
\]
Hence any solution $c_{jk}$ of \eqref{eq:ansatz} or \eqref{eq:modsystem} proves \eqref{eq:identity}, while \eqref{eq:modsystem} may miss a solution of \eqref{eq:identity} if $\mathfrak a\subsetneq\mathfrak p$.

To test membership in $\mathfrak a$ and perform the reduction modulo $\mathfrak a$ in \eqref{eq:modsystem}, we use the \textbf{normal form} $\operatorname{NF}_{\mathfrak a}$, the remainder on division by a Gr\"obner basis of $\mathfrak a$ for a fixed monomial order. For $P\in\mathbb F(s)[y]$,\cite[Chap.~2, \S6, Prop.~1 and Cor.~2]{coxlittleoshea2025}
\[
 P\in\mathfrak a \quad\Longleftrightarrow\quad \operatorname{NF}_{\mathfrak a}(P)=0.
\]

We find relations as first integrals. Following Boulier and Lemaire,\cite[Def.~7]{boulierlemaire2015} a \textbf{first integral} modulo $\mathfrak a$ is a polynomial
\[
 H\in\mathbb{F}[s,y]\quad\text{with}\quad D_sH\in\mathfrak a .
\]
Since $D_sH\in\mathfrak a\subseteq\ker\operatorname{ev}$, \eqref{eq:evcommute} gives $D_s\operatorname{ev}(H)=0$, so $\operatorname{ev}(H)$ is a constant $c_H$. We read it off at the empty interval, $s=0$ for the CUE and LUE and $s\to\infty$ for the GUE, where $P_J=0$ and $S=I$. Then $\operatorname{ev}(H-c_H)=0$, and we add the relation $H-c_H$ to $\mathfrak a$.

As in Ref.~\onlinecite[Sec.~4.5]{boulierlemaire2015}, we make an ansatz for $H$ and search in two stages, the second following Bornemann's recursive construction.\cite[App.~B.1]{bornemann2024lis} Let $Y_1,\ldots,Y_{M_0}$ be the \textbf{base auxiliaries}, those without polynomial factors $x^k$. The two stages use the ansatzes
\begin{itemize}
 \item[(a)] collecting all nonconstant monomials of degree at most $\tau$ in $s,y_1,\ldots,y_{M_0}$,
 \[
  H=\sum_{1\le e_0+e_1+\cdots+e_{M_0}\le\tau}\beta_e\,s^{e_0}y_1^{e_1}\cdots y_{M_0}^{e_{M_0}},
 \]
 for $\tau=1,\ldots,\tau_{\max}$, with this sweep repeated until $\mathfrak a$ stabilizes,
 \item[(b)] for each further auxiliary $Y_\ell$, $\ell>M_0$, in increasing degree of its polynomial factors,
 \[
  H=y_\ell-\sum_{1\le e_0+e_1+\cdots+e_{M_0}\le\tau_\ell}\beta_e\,s^{e_0}y_1^{e_1}\cdots y_{M_0}^{e_{M_0}},
 \]
 with $\tau_\ell$ raised until a solution is found or a prescribed degree bound is reached.
\end{itemize}
In both stages, the $\beta_e\in\mathbb F$ are unknowns. Since $D_s$ and $\operatorname{NF}_{\mathfrak a}$ are linear, the condition
\[
 \operatorname{NF}_{\mathfrak a}(D_sH)=0
\]
is linear in the $\beta_e$. Clearing denominators in $s$ and comparing the coefficients of $s^ay^e$ gives, as for~\eqref{eq:modsystem}, a linear system, now over $\mathbb F$. Each solution is a first integral, and its constant $c_H$ gives the relation $H-c_H$.

Finally, we solve \eqref{eq:modsystem} as \eqref{eq:ansatz} with $t_k$ and $b_j$ replaced by their normal forms. We conjecture that $\mathfrak a=\mathfrak p$ for the CUE and for the LUE with the Laguerre parameter $\alpha$ treated as an indeterminate.

It remains to compute the closed system of Tracy--Widom differential equations. This is the task of the main algorithm in Sec.~\ref{sec:closure}.

\subsection{Tracy--Widom calculus and operator words}\label{sec:words}

From now on,
\[
 J=(a_1,a_2)\cup(a_3,a_4)\cup\cdots\cup(a_{n-1},a_n),\qquad a_1<a_2<\cdots<a_n,
\]
with $\epsilon_i=+1$ if $a_i$ is a right and $\epsilon_i=-1$ if it is a left endpoint of $J$. Everything above carries over. For the finite-$N$ expansions, we return to a single parameter $s$.

A \textbf{word} is a finite sequence of noncommuting \textbf{atoms}, read from right to left and applied to the constant $1$. Atoms act on functions of the \textbf{slot} $x$ and of the endpoints $a=(a_1,\ldots,a_n)$, that is, on the spaces
\[
 \mathsf X=\{\text{functions of } x \text{ and } a\},
 \qquad
 \mathsf E=\{\text{functions of } a\},
 \qquad 1\in\mathsf E .
\]
We write $T^\dagger$ for the formal adjoint of $T$ with respect to the inner product $\int_\mathcal{D} f g\,dx$. The atoms are
\[
\begin{aligned}
 &s_i\colon \mathsf X\to\mathsf E,\ f(x,a)\mapsto f(a_i,a),
 &\qquad\quad &s_i^\dagger\colon \mathsf E\to\mathsf X,\ c\mapsto c\,\delta(x-a_i),\\
 &f\colon \mathsf E\to\mathsf X \text{ or } \mathsf X\to\mathsf X,\ g\mapsto f g,
 &&f^\dagger\colon \mathsf X\to\mathsf E,\ g\mapsto \textstyle\int_\mathcal{D} f g\,dx,\\
 &K,\ P_J,\ S\colon \mathsf X\to\mathsf X,
 &&K^\dagger=K,\ P_J^\dagger=P_J,\ S^\dagger\colon \mathsf X\to\mathsf X,\\
 &D_x,\ D_i\colon \mathsf X\to\mathsf X \text{ and } \mathsf E\to\mathsf E,
 &&D_x^\dagger=-D_x-m'\colon \mathsf X\to\mathsf X,
\end{aligned}
\]
where $f$ is a function such as $\phi_\nu$ or $x^k$, acting by multiplication, and
\[
 D_x:=m(x)\,\partial_x,\qquad D_i:=m(a_i)\,\partial_{a_i}.
\]
In particular, $D_x=0$ on $\mathsf E$. The atoms $S=(I-KP_J)^{-1}$ and $S^\dagger=(I-P_JK)^{-1}$ are \textbf{constructed} from $K$ and $P_J$, and all other atoms are \textbf{basic}.
So $s_i$ and $f^\dagger$ close the slot, $s_i^\dagger$ and $f$ applied to an expression in $a_1,\ldots,a_n$ open it, and the other atoms keep it. A word is \textbf{admissible} if the codomain of each atom is the domain of the next atom to its left. For instance, $K\,\phi_1\,s_i\,S\,\phi_1$ is admissible,
\[
 \mathsf E \;\xrightarrow{\ \phi_1\ }\; \mathsf X \;\xrightarrow{\ S\ }\; \mathsf X \;\xrightarrow{\ s_i\ }\; \mathsf E \;\xrightarrow{\ \phi_1\ }\; \mathsf X \;\xrightarrow{\ K\ }\; \mathsf X ,
\]
and applied to $1$ it gives
\[
 1 \;\mapsto\; \phi_1(x) \;\mapsto\; (S\phi_1)(x) \;\mapsto\; (S\phi_1)(a_i) \;\mapsto\; \phi_1(x)\,(S\phi_1)(a_i) \;\mapsto\; (K\phi_1)(x)\,(S\phi_1)(a_i).
\]
Note that $S$ depends on $a$ through $P_J$, while $\phi_1$ does not. Linear combinations of words have coefficients in $\mathbb{F}(a_1,\ldots,a_n)$.

Basic atoms carry a distributional kernel, e.g., $k(\xi,\eta)$ for $K$ and $\mathbf 1_J(\xi)\,\delta(\xi-\eta)$ for $P_J$.

The \textbf{commutator} of two words $T$ and $W$ is
\[
 [T,W]:=TW-WT,\qquad\text{so that}\qquad TW=WT+[T,W].
\]

Table~\ref{tab:dictionary} collects the dictionary between the classical Tracy--Widom notation and the operator words used here, including the commutators of basic atoms.

The Tracy--Widom auxiliaries generalize to the \textbf{moments} of the endpoint values and of the pairings, and to the resolvent kernel $SK$ at pairs of endpoints,
\[
\begin{aligned}
 (q_{ik})_\nu&:=\bigl(S\,x^k\phi_\nu\bigr)(a_i),
 &\qquad
 r(a_i,a_j)&:=(SK)(a_i,a_j),\\
 (U_{kl})_{\mu\nu}&:=\int_J x^k\phi_\mu\,\bigl(S\,x^l\phi_\nu\bigr)\,dx .
\end{aligned}
\]
Here $(SK)(\xi,\eta)$ denotes the kernel of $SK$, as in \eqref{eq:twlogder}. As words, these terms translate to
\[
 (q_{ik})_\nu=s_i\,S\,x^k\phi_\nu,
 \qquad
 (U_{kl})_{\mu\nu}=\phi_\mu^\dagger\,x^k\,P_J\,S\,x^l\phi_\nu,
 \qquad
 r(a_i,a_j)=s_i\,S\,K\,s_j^\dagger .
\]
The moments without factors $x^k$, the $(q_{i0})_\nu$ and $(U_{00})_{\mu\nu}$, are the base auxiliaries of Sec.~\ref{sec:relations}. For example, the endpoint values of Sec.~\ref{sec:integrable} are
\[
 q_\nu=(q_{10})_\nu\qquad(a_1=s,\ a_2\to\infty),
\]
and the pairings of Sec.~\ref{sec:expansions},
\[
 u_{\rho\sigma}=g_\rho^\dagger\,P_J\,S\,f_\sigma ,
\]
are $\mathbb F$-linear combinations of the $(U_{kl})_{\mu\nu}$ if, as in our applications, $f_\sigma$ and $g_\rho$ belong to the $\mathbb F$-span of the functions $x^k\phi_\nu$.

For general $J$, the logarithmic derivative \eqref{eq:twlogder} reads\cite[Eq.~(1.3)]{tracy1994fredholm}
\begin{equation}\label{eq:twlogdergen}
 \frac{D_iF}{F}=-\epsilon_i\,m(a_i)\,(SK)(a_i,a_i)=-\epsilon_i\,C_{\mu\nu}\,\bigl(D_i(q_{i0})_\nu\bigr)\,(q_{i0})_\mu,
\end{equation}
which is \eqref{eq:twlogder} for $J=(s,\infty)$, where $\epsilon_1=-1$.

\begin{table}[H]
\caption{Dictionary between Tracy--Widom notation and operator words. Here $x$ is the generic name of the free slot, $P_J$ the cutoff to $J$, words are read from right to left and applied to the constant $1$, and repeated component indices are summed according to Einstein's summation convention.}
\label{tab:dictionary}
\begin{ruledtabular}
\begin{tabular}{ll}
Tracy--Widom notation & Operator word\\
\hline
$f(a_i)$ & $s_i f$\\
$\delta(x-a_i)$ & $s_i^\dagger$ acts by $c\mapsto c\,\delta(x-a_i)$\\
$x^k f(x)$,\ $\phi_\nu(x)\,g(x)$ & $x^k f$,\ $\phi_\nu g$\\
$\mathbf 1_J(x)\,f(x)$ & $P_J f$\\
$\int_\mathcal{D} k(\xi,\eta)\,f(\eta)\,d\eta$ & $K f$\\
$\int_\mathcal{D} f(x)\,g(x)\,dx$ & $f^\dagger$ acts by $g\mapsto\int_\mathcal{D} f g\,dx$\\
$(I-K)^{-1}$ on $L^2(J)$ & $S=(I-KP_J)^{-1}$\\
$m(x)\,\partial_x$,\ $m(a_i)\,\partial_{a_i}$ & $D_x$,\ $D_i$\\
\hline
$\bigl((I-K)^{-1}x^k\phi_\nu\bigr)(a_i)$ & $(q_{ik})_\nu=s_i S x^k \phi_\nu$\\
$\int_J x^k\phi_\mu\,\bigl((I-K)^{-1}x^l\phi_\nu\bigr)\,dx$ & $(U_{kl})_{\mu\nu}=\phi_\mu^\dagger x^k P_J S x^l \phi_\nu$\\
$\bigl((I-K)^{-1}K\bigr)(a_i,a_j)$ & $r(a_i,a_j)=s_i S K s_j^\dagger$\\
\hline
$(\xi-\eta)\,k(\xi,\eta) = C_{\mu\nu}\,\phi_\nu(\xi)\,\phi_\mu(\eta)$ & $[x,K] = C_{\mu\nu}\,\phi_\nu\phi_\mu^\dagger$\\
$m\phi' = A\phi$ & $[D_x,\phi_\nu] = A_{\nu\mu}(x)\,\phi_\mu$\\
$\partial_{a_i}\mathbf 1_J = \epsilon_i\,\delta(x-a_i)$ & $[D_i,P_J] = \epsilon_i\, m(a_i)\, s_i^\dagger s_i$\\
$\partial_x\mathbf 1_J = -\sum_i\epsilon_i\,\delta(x-a_i)$ & $[D_x,P_J] = -\sum_i\epsilon_i\, m(a_i)\, s_i^\dagger s_i$\\
chain rule for $f(x,a)$ at $x=a_j$ & $[D_i,s_j]=\delta_{ij}\,s_iD_x$\\
$\partial(I-V)^{-1}=(I-V)^{-1}(\partial V)(I-V)^{-1}$ & $[T,S]=S\,[T,KP_J]\,S$\\
$\bigl((I-K)^{-1}K\bigr)(a_i,a_j)=\dfrac{C_{\mu\nu}\,q_\nu(a_i)\,q_\mu(a_j)}{a_i-a_j}$ & $s_i S K s_j^\dagger=\dfrac{C_{\mu\nu}\,(q_{i0})_\nu\,(q_{j0})_\mu}{a_i-a_j}\quad(i\ne j)$\\
operator with kernel $t(\xi,\eta)$ & $T^\dagger$ acts by the kernel $t(\eta,\xi)$\\
$k(\xi,\eta)=k(\eta,\xi)$ & $K^\dagger=K,\ x^\dagger=x,\ P_J^\dagger=P_J,\ S^\dagger=(I-P_JK)^{-1}$\\
integration by parts & $D_x^\dagger=-D_x-m'(x)$\\
\end{tabular}
\end{ruledtabular}
\end{table}

\FloatBarrier
\section{Algorithm}\label{sec:algo}

We seek to extend \emph{a given} set of Tracy--Widom auxiliaries to a list $Y_1,\ldots,Y_M$ closed under endpoint differentiation:
\begin{equation}\label{eq:closed}
 D_iY_\ell(a)=P_{i\ell}\bigl(a,Y(a)\bigr),\qquad P_{i\ell}\in\mathbb{F}(a_1,\ldots,a_n)[y_1,\ldots,y_M]\qquad(i=1,\ldots,n,\ \ell=1,\ldots,M).
\end{equation}
The algorithm reduces each derivative by two moves (Sec.~\ref{sec:moves}), evaluates the commutators they leave (Sec.~\ref{sec:commutators}) and iterates over newly generated auxiliaries (Sec.~\ref{sec:closure}).

\subsection{Moves and equivalence classes}\label{sec:moves}

The algorithm reduces a derivative by two \textbf{moves} across a subword $W$. A derivative $D\in\{D_i,D_x\}$ moves right to the atom $\phi_\nu$ that opens the slot, and $x$ moves left to the atom $B\in\{s_i,\phi_\mu^\dagger\}$ that closes~it:
\[
\begin{aligned}
 &\text{(i)} && D\,W\,\phi_\nu=W\,D\,\phi_\nu+[D,W]\,\phi_\nu, &&\qquad D_x\,\phi_\nu=A_{\nu\mu}\,\phi_\mu,\quad D_i\,\phi_\nu=0,\\
 &\text{(ii)} && B\,W\,x=B\,x\,W+B\,[W,x], &&\qquad s_i\,x=a_i\,s_i,\quad \phi_\mu^\dagger x=(x\phi_\mu)^\dagger .
\end{aligned}
\]
The rationale is as follows:

In (i), $m\phi'=A\phi$ gives the $x$-derivative of $\phi_\nu$, while its endpoint derivatives vanish since $\phi_\nu$ is independent of the endpoints.

In (ii), one factor of $x$ crosses $W$ to $B$. Endpoint evaluation replaces $x$ by $a_i$. In a pairing, $x$ and~$\phi_\mu$ combine into a single function $x\mapsto x\phi_\mu(x)$ on the left.

Words in the nonderivative atoms form the \textbf{coefficient algebra}. For a consistent rewriting of words, we include two identities:
\begin{itemize}
 \item[(a)] the \textbf{inverse identities}, from the definitions of $S$ and $S^\dagger$,
 \[
  SK=KS^\dagger,\qquad S^\dagger P_J=P_JS,\qquad KP_JS=S-I,\qquad S^\dagger=I+P_JSK.
 \]
 We apply the first three identities from left to right, leaving $S^\dagger$ unexpanded.
 \item[(b)] \textbf{duality}: $w=w^\dagger$ for every word $w$ from $\mathsf E$ to $\mathsf E$ in the coefficient algebra, e.g., $\phi_\mu^\dagger S^\dagger s_i^\dagger=s_i\,S\,\phi_\mu$; it identifies words that differ only in reading direction, so that each auxiliary has a single name.
\end{itemize}
Words related by moves, commutators, (a) and (b) are \textbf{equivalent}, $w\sim w'$, and have the same value. The algorithm computes with equivalence classes. Since move (ii) carries every $x$ to the left, it represents each derivative as a polynomial in
\[
 \mathbb{F}(a_1,\ldots,a_n)\bigl[(q_{i0})_\nu,\ (U_{k0})_{\mu\nu},\ r(a_i,a_j)\bigr]\qquad(i\ne j).
\]

\subsection{Evaluation of commutators}\label{sec:commutators}

The moves leave commutators $[T,W]$ of a subword $W$ with $T\in\{D_i,D_x,x\}$. We evaluate them in two steps.

First, two rules reduce $[T,W]$ to commutators of $T$ with basic atoms:
\begin{itemize}
 \item[(a)] the \textbf{Leibniz rule}
 \[
  [T,W_1W_2]=[T,W_1]\,W_2+W_1\,[T,W_2],
 \]
 \item[(b)] the \textbf{inverse rule}, from $S^{-1}=I-KP_J$,
 \[
  [T,S]=S\,[T,KP_J]\,S .
 \]
\end{itemize}

Second, we compute the commutators of $T$ with basic atoms at the kernel level, from their distributional kernels (Sec.~\ref{sec:words}). The Dirac delta calculus behind this is explained in the master's thesis of Alexander\cite[Chap.~3]{alexander2026thesis}. For the basic atoms that occur, except $[D_x,K]$, it gives
\[
\begin{aligned}
 &[D_i,s_j]=\delta_{ij}\,s_iD_x, && && [D_i,P_J]=\epsilon_i\,m(a_i)\,s_i^\dagger s_i,\\
 &[D_x,x]=m, && [D_x,\phi_\nu]=A_{\nu\mu}\,\phi_\mu, && [D_x,P_J]=-\textstyle\sum_i\epsilon_i\,m(a_i)\,s_i^\dagger s_i,\\
 &[x,K]=C_{\kappa\lambda}\,\phi_\lambda\phi_\kappa^\dagger, && && [x,P_J]=0,
\end{aligned}
\]
and $D_i$ commutes with $x$, $\phi_\nu$, $\phi_\mu^\dagger$ and $K$, since these do not depend on the endpoints. Derivatives never need to pass $s_j^\dagger$ in the algorithm. Table~\ref{tab:dictionary} gives these rules in Tracy--Widom notation. 

The details for computing $[D_x,K]$ are as follows. Integration by parts gives its kernel as
\[
 m(\xi)\,\partial_\xi k(\xi,\eta)+\partial_\eta\bigl(m(\eta)\,k(\xi,\eta)\bigr).
\]
We differentiate the numerator $\phi(\xi)^{\mathsf T}C^{\mathsf T}\phi(\eta)$ of $k$ with $m\phi'=A\phi$ and its denominator $\xi-\eta$ directly:
\[
\begin{aligned}
 m(\xi)\,\partial_\xi k(\xi,\eta)+\partial_\eta\bigl(m(\eta)\,k(\xi,\eta)\bigr)
 ={}&\frac{\phi(\xi)^{\mathsf T}\bigl(A(\xi)^{\mathsf T}C^{\mathsf T}+C^{\mathsf T}A(\eta)\bigr)\phi(\eta)}{\xi-\eta}\\
 &-\Bigl(\frac{m(\xi)-m(\eta)}{\xi-\eta}-m'(\eta)\Bigr)\frac{\phi(\xi)^{\mathsf T}C^{\mathsf T}\phi(\eta)}{\xi-\eta}.
\end{aligned}
\]
Since $A^{\mathsf T}C+CA=0$ and $C^{\mathsf T}=-C$,
\[
 A(\xi)^{\mathsf T}C^{\mathsf T}+C^{\mathsf T}A(\eta)=C\bigl(A(\xi)-A(\eta)\bigr).
\]
With
\[
 \Delta_m(\xi,\eta):=\frac{m(\xi)-m(\eta)}{\xi-\eta}-m'(\eta),
\]
the kernel of $[D_x,K]$ is therefore
\[
 \phi(\xi)^{\mathsf T}C\Bigl(\frac{A(\xi)-A(\eta)}{\xi-\eta}+\frac{\Delta_m(\xi,\eta)}{\xi-\eta}\,I\Bigr)\phi(\eta).
\]
Both divided differences are polynomial, since $\Delta_m(\eta,\eta)=0$, so the kernel has finite rank. Writing $A(x)=\sum_r A_r x^r$ and $m(x)=\sum_r m_r x^r$ gives
\begin{equation}\label{eq:DxK}
 [D_x,K]=\sum_{c,e\ge0}\bigl(CA_{c+e+1}+(e+1)\,m_{c+e+2}\,C\bigr)_{\nu\mu}\,x^c\,\phi_\nu\,\phi_\mu^\dagger\,x^e .
\end{equation}

\subsection{Termination and endpoint resolvent}\label{sec:termination}

The commutators of Sec.~\ref{sec:commutators} fix the order of the moves. Only one of them contains a derivative,
\[
 [D_i,s_i]=s_iD_x .
\]
Thus one application of move (i) for $D_i$ and, if needed, one for $D_x$ move all derivatives to the right.

Move (i) introduces polynomial multipliers through $[D_x,x]$, $[D_x,\phi_\nu]$ and $[D_x,K]$. Move (ii) removes them. By the inverse rule,
\[
 [x,S]=S\,[x,K]\,P_J\,S,
\]
so the commutators with $x$ contain no $x$. Hence
\begin{itemize}
 \item[(a)] (ii) comes after (i), since $[x,D_x]=-m$ would reintroduce powers of $x$,
 \item[(b)] each move (ii) removes one $x$, and the factor $\phi_\kappa^\dagger$ splits the word into products of auxiliaries.
\end{itemize}
So the reduction of $D_i(q_{ik})_\nu$ and $D_i(U_{kl})_{\mu\nu}$ stops. After at most two moves (i), each word contains finitely many factors $x$, and the moves (ii) remove them one by one without creating new ones.

The commutators $[D_i,P_J]$ and $[D_x,P_J]$ leave endpoint resolvents $r(a_i,a_j)=s_i\,S\,K\,s_j^\dagger$ in the reduced derivatives. For $i\ne j$, we evaluate them by absorbing $x$ on both sides, $s_i\,x=a_i\,s_i$ and $x\,s_j^\dagger=a_j\,s_j^\dagger$, so
\[
 r(a_i,a_j)=s_i\,S\,K\,s_j^\dagger=\frac{s_i\,[x,SK]\,s_j^\dagger}{a_i-a_j}.
\]
With the inverse identities and the inverse rule for $S^\dagger$,
\[
 [x,SK]=[x,K]\,S^\dagger+K\,S^\dagger P_J\,[x,K]\,S^\dagger=S\,[x,K]\,S^\dagger .
\]
Inserting $[x,K]$ and $\phi_\kappa^\dagger S^\dagger s_j^\dagger=s_j\,S\,\phi_\kappa$ (duality) gives the formula of Tracy and Widom,\cite[Eq.~(1.7a)]{tracy1994fredholm}
\[
 r(a_i,a_j)=\frac{C_{\kappa\lambda}\,(q_{i0})_\lambda\,(q_{j0})_\kappa}{a_i-a_j}.
\]

\subsection{Operator-level example}\label{sec:opexample}

Let $J=(a_1,a_2)$ and consider $(q_{11})_\nu=s_1Sx\phi_\nu$. Move (i) acts first with $D_1$, then with $D_x$. The endpoint commutators are
\[
 [D_1,P_J]=-m(a_1)s_1^\dagger s_1,\qquad
 [D_x,P_J]=m(a_1)s_1^\dagger s_1-m(a_2)s_2^\dagger s_2.
\]
Moving $D_1$ to the right gives
\[
\begin{aligned}
 D_1(q_{11})_\nu
 &=[D_1,s_1]Sx\phi_\nu+s_1[D_1,S]x\phi_\nu
 &&\text{\footnotesize move (i): $D_1$}\\[4pt]
 &=s_1D_xSx\phi_\nu+s_1SK[D_1,P_J]Sx\phi_\nu
 &&\text{\footnotesize chain and inverse rules}\\[4pt]
 &=s_1D_xSx\phi_\nu-m(a_1)s_1SKs_1^\dagger(q_{11})_\nu
 &&\text{\footnotesize endpoint commutator}.
\end{aligned}
\]
The derivative $D_x$ now moves through $S$ and $x$ to $\phi_\nu$:
\[
\begin{aligned}
 D_xSx\phi_\nu
 &=SD_xx\phi_\nu+[D_x,S]x\phi_\nu
 &&\text{\footnotesize move (i): past $S$}\\[4pt]
 &=SxD_x\phi_\nu+Sm\phi_\nu+[D_x,S]x\phi_\nu
 &&\text{\footnotesize $[D_x,x]=m$}\\[4pt]
 &=SxA_{\nu\mu}\phi_\mu+Sm\phi_\nu+[D_x,S]x\phi_\nu
 &&\text{\footnotesize $m\phi'=A\phi$}.
\end{aligned}
\]
The remaining commutator is
\[
\begin{aligned}
 [D_x,S]
 &=S[D_x,K]P_JS+SK[D_x,P_J]S
 &&\text{\footnotesize inverse rule}\\[4pt]
 &=S[D_x,K]P_JS+m(a_1)SKs_1^\dagger s_1S
 &&\text{\footnotesize endpoint commutator}\\
 &\quad-m(a_2)SKs_2^\dagger s_2S.
\end{aligned}
\]
Inserting these expressions makes the cancellation of the $a_1$-terms explicit:
\[
\begin{aligned}
 D_1(q_{11})_\nu
 ={}&s_1SxA_{\nu\mu}\phi_\mu+s_1Sm\phi_\nu
 +s_1S[D_x,K]P_JSx\phi_\nu\\[3pt]
 &+\cnl{m(a_1)s_1SKs_1^\dagger(q_{11})_\nu}
 &&\text{\footnotesize from $[D_x,P_J]$}\\[3pt]
 &-\cnl{m(a_1)s_1SKs_1^\dagger(q_{11})_\nu}
 &&\text{\footnotesize from $[D_1,P_J]$}\\[3pt]
 &-m(a_2)r(a_1,a_2)(q_{21})_\nu
 &&\text{\footnotesize endpoint resolvent}.
\end{aligned}
\]

In this result, powers of $x$ stand to the right of $S$: in $s_1SxA_{\nu\mu}\phi_\mu$, in $s_1Sm\phi_\nu$, since $m$ is a polynomial, and in $s_1S[D_x,K]P_JSx\phi_\nu$, which by Sec.~\ref{sec:commutators} is an $\mathbb F$-linear combination of
\[
 \bigl(s_1Sx^c\phi_\lambda\bigr)\bigl(\phi_\kappa^\dagger x^eP_JSx\phi_\nu\bigr)\qquad(c,e\ge0).
\]
So it remains to reduce the words $s_iSx^{l+1}\phi_\nu$ and $\phi_\mu^\dagger x^kP_JSx^{l+1}\phi_\nu$ ($k,l\ge0$). Move (ii) does this one factor $x$ at a time. The inverse rule and integrability give
\[
 [S,x]=-S[x,K]P_JS=-C_{\kappa\lambda}S\phi_\lambda\phi_\kappa^\dagger P_JS,
\]
so for the first word we obtain the recurrence
\[
\begin{aligned}
(q_{i,l+1})_\nu = s_iSx\;x^l\phi_\nu
 &=s_ixSx^l\phi_\nu+s_i[S,x]x^l\phi_\nu
 &&\text{\footnotesize move (ii): past $S$}\\[4pt]
 &=a_i s_iSx^l\phi_\nu+s_i[S,x]x^l\phi_\nu
 &&\text{\footnotesize endpoint evaluation}\\[4pt]
 &=a_i s_iSx^l\phi_\nu-C_{\kappa\lambda}(s_iS\phi_\lambda)(\phi_\kappa^\dagger P_JSx^l\phi_\nu)
 &&\text{\footnotesize insert $[S,x]$}\\[4pt]
 &=a_i(q_{il})_\nu-C_{\kappa\lambda}(q_{i0})_\lambda(U_{0l})_{\kappa\nu}
 &&\text{\footnotesize identify additional auxiliaries}.
\end{aligned}
\]
For the second word, transferring $x$ to the function on the left gives the recurrence
\[
\begin{aligned}
(U_{k,l+1})_{\mu\nu} &=\phi_\mu^\dagger x^kP_JSx\;x^l\phi_\nu\\[4pt] 
 &=\phi_\mu^\dagger x^kP_JxSx^l\phi_\nu+\phi_\mu^\dagger x^kP_J[S,x]x^l\phi_\nu
 &&\text{\footnotesize move (ii): past $S$}\\[4pt]
 &=\phi_\mu^\dagger x^{k+1}P_JSx^l\phi_\nu-C_{\kappa\lambda}(\phi_\mu^\dagger x^kP_JS\phi_\lambda)(\phi_\kappa^\dagger P_JSx^l\phi_\nu)
 &&\text{\footnotesize $[x,P_J]=0$, insert $[S,x]$}\\[4pt]
 &=(U_{k+1,l})_{\mu\nu}-C_{\kappa\lambda}(U_{k0})_{\mu\lambda}(U_{0l})_{\kappa\nu}
 &&\text{\footnotesize identify additional auxiliaries}.
\end{aligned}
\]
Thus each application of move (ii) lowers the power of $x$ on the right of $S$ by one, and iteration gives
\[
 D_1(q_{11})_\nu\in
 \mathbb F(a_1,a_2)\bigl[(q_{i0})_\mu,(U_{k0})_{\mu\lambda},r(a_1,a_2)\bigr].
\]

\subsection{Closure of the system}\label{sec:closure}

The closure repeats the reduction of Sec.~\ref{sec:moves} on a growing list:
\begin{enumerate}
 \item Start with the input list $Y_1,\ldots,Y_M$.
 \item For every $Y_\ell$ in the list and $i=1,\ldots,n$, reduce $D_i\,Y_\ell$ and evaluate each $r(a_i,a_j)$ by the endpoint resolvent formula.
 \item Append the Tracy--Widom auxiliaries of the results that are not yet in the list, and repeat step 2 for them.
\end{enumerate}
The algorithm stops when step 3 appends nothing, and the list then satisfies~\eqref{eq:closed}. For any finite list of components of $q_{ik}$ and $U_{kl}$, the
closure terminates. Indeed, by Secs.~\ref{sec:moves}--\ref{sec:termination},
each reduction is finite and can add only components of $q_{i0}$
and $U_{k0}$, up to duality. Since
$[D_i,P_JS]=S^\dagger[D_i,P_J]S$, we~have
\[
 D_i U_{k0}=\epsilon_i m(a_i)\,q_{ik}q_{i0}^{\mathsf T}.
\]
By Sec.~\ref{sec:opexample} and $U_{0l}=U_{l0}^{\mathsf T}$,
the right-hand side involves only $q_{i0}$ and $U_{l0}$ with $l<k$.
Thus the reductions of the input derivatives and of all $D_jq_{i0}$
already bound the moment indices throughout the closure.
Cf. the degree bounds in Ref.~\onlinecite[p.~37]{tracy1994fredholm} and Ref.~\onlinecite[pp.~382--383]{MR1365352}.

\section{Implementation and examples}\label{sec:implementation}

We implemented the main algorithm in SageMath,\cite{sagemath} and provide the code (including the examples of this paper) as supplementary material for download at
\[
\text{\url{https://github.com/Frederik-Alexander/twclosure}}
\]
The code carries out a move across a subword $W$ by commuting adjacent atoms one at a time, first for endpoint derivatives, then for $D_x$, then for $x$. For a new basic atom, we specify its domain, codomain, and distributional kernel. For an inverse or adjoint atom, we record its construction from existing atoms instead.

The closure of Sec.~\ref{sec:closure} applies this reduction to each $D_iY_\ell$. The relations of Sec.~\ref{sec:relations} and the coefficients $c_{jk}$ are computed with Gr\"obner basis methods and linear algebra over rational functions in SageMath.

\subsection{Example: Airy kernel and the auxiliaries used in Choup's formula}\label{sec:airy}

The Airy kernel is integrable with\cite[Sec.~III~B]{tracy1994fredholm}
\[
 \phi=\begin{pmatrix}\operatorname{Ai}\\ \operatorname{Ai}'\end{pmatrix},\qquad
 m=1,\qquad
 A(x)=\begin{pmatrix}0&1\\ x&0\end{pmatrix},\qquad
 C=\begin{pmatrix}0&-1\\ 1&0\end{pmatrix}.
\]
We take $J=(a_1,a_2)$, so $\epsilon_1=-1$ and $\epsilon_2=1$.

As input we take two of Choup's nine auxiliaries \eqref{eq:ChoupAux}, the moments
\[
 u_2=(U_{20})_{11}=\phi_1^\dagger\,x^2P_JS\,\phi_1,\qquad
 w_1=(U_{10})_{22}=\phi_2^\dagger\,xP_JS\,\phi_2 .
\]
In the supplementary code, the call reads

\medskip
\noindent\begin{minipage}{\linewidth}
\begin{center}\begin{varwidth}{\linewidth}
\begin{verbatim}
from twclosure import *
model(m=1, A=[[0, 1], [x, 0]], C=[[0, -1], [1, 0]], n=2)
system = closure(u2=phi[1].dagger()*x^2*P*S*phi[1],
                 w1=phi[2].dagger()*x*P*S*phi[2])
print(system)
\end{verbatim}
\end{varwidth}\end{center}
\end{minipage}
\medskip

It prints the closed system, eleven auxiliaries and twenty-two equations. The new auxiliaries are named after their moments:

\medskip
\noindent\begin{minipage}{\linewidth}
\begin{center}\begin{varwidth}{\linewidth}
\begin{verbatim}
r(a1, a2) = -q10_2*q20_1/(a1 - a2) + q10_1*q20_2/(a1 - a2)
D1 q10_1 = -U00_11*q10_1 - q20_1*r(a1, a2) + q10_2
D1 U00_11 = -q10_1^2
D1 w1 = U00_22*q10_1*q10_2 - U00_12*q10_2^2 - a1*q10_2^2
...
\end{verbatim}
\end{varwidth}\end{center}
\end{minipage}
\medskip

In mathematical notation, these lines read
\[
\begin{aligned}
 r(a_1,a_2)&=\frac{(q_{10})_1(q_{20})_2-(q_{10})_2(q_{20})_1}{a_1-a_2},\\
 D_1(q_{10})_1&=(q_{10})_2-(U_{00})_{11}(q_{10})_1-r(a_1,a_2)\,(q_{20})_1,\\
 D_1(U_{00})_{11}&=-(q_{10})_1^2,\\
 D_1w_1&=(U_{00})_{22}(q_{10})_1(q_{10})_2-(U_{00})_{12}(q_{10})_2^2-a_1(q_{10})_2^2,\\
 \ldots
\end{aligned}
\]
The closed system consists of the input, the endpoint values $(q_{10})_\nu$, $(q_{20})_\nu$ $(\nu=1,2)$ and the new moments $(U_{00})_{11}$, $(U_{00})_{12}$, $(U_{00})_{22}$, $(U_{01})_{12}$, $(U_{10})_{11}$.

In the notation of Tracy and Widom, $q_i=(q_{i0})_1$ and $p_i=(q_{i0})_2$, and in Choup's 
\[
 u_k=(U_{k0})_{11},\qquad v_k=(U_{k0})_{21}=(U_{0k})_{12},\qquad w_k=(U_{k0})_{22},
\]
where the second form of $v_k$ follows by duality (Sec.~\ref{sec:moves}). For $k=0$, these are the $u,v,w$ of Tracy and Widom, and the equations agree with theirs\cite[Eqs.~(2.15)--(2.18), (3.4) and (3.5)]{tracy1994fredholm}. Hence the closure generates the other seven of Choup's nine auxiliaries. For $a_1=s$ and $a_2\to\infty$, where $(q_{20})_\nu\to0$, the equations for $D_1$ become the closed system consisting of \eqref{eq:TWAiry} and \eqref{eq:ChoupODE}, with $q=q_1$ and $p=p_1$.

\section{Applications to Edgeworth expansions}\label{sec:applications}

We now apply the same procedure to the CUE and the LUE: we expand the kernel, close the system of Tracy--Widom auxiliaries, find the relations and solve \eqref{eq:modsystem} for the $c_{jk}$. We compute $G_1,G_2,G_3$ and believe that the procedure extends to any asymptotic order.

\subsection{CUE in the bulk}\label{sec:cue}

The eigenangles of the CUE of size $N$ form a determinantal point process with kernel,\cite[Sec.~V~D, p.~64]{tracy1994fredholm} omitting the phase factor $e^{i(N-1)(\theta-\theta')/2}$,
\[
 \frac{\sin\bigl(N(\theta-\theta')/2\bigr)}{2\pi\sin\bigl((\theta-\theta')/2\bigr)}.
\]
In the variables $\xi=N(\theta-\theta_0)/(2\pi)$ and $\eta=N(\theta'-\theta_0)/(2\pi)$, for any fixed $\theta_0$ and with unit mean spacing, it becomes
\[
 k_N(\xi,\eta)=\frac{\sin\bigl(\pi(\xi-\eta)\bigr)}{N\sin\bigl(\pi(\xi-\eta)/N\bigr)}\;\longrightarrow\;k(\xi,\eta)=\frac{\sin\bigl(\pi(\xi-\eta)\bigr)}{\pi(\xi-\eta)}\qquad(N\to\infty).
\]
We take $J=(-s/2,s/2)$. The sine kernel $k$ is integrable with\cite[Sec.~III~A]{tracy1994fredholm}
\[
 \phi=\frac1{\sqrt\pi}\begin{pmatrix}\sin\pi x\\ \cos\pi x\end{pmatrix},\qquad
 m=1,\qquad
 A=\begin{pmatrix}0&\pi\\ -\pi&0\end{pmatrix},\qquad
 C=\begin{pmatrix}0&-1\\ 1&0\end{pmatrix},
\]
so $\mathbb F=\mathbb Q(\pi)$ and $D_s=d/ds$.

The finite and the limit kernel differ by a factor,
\[
 k_N(\xi,\eta)=k(\xi,\eta)\,\frac{\tau}{\sin\tau},\qquad \tau=\frac{\pi(\xi-\eta)}{N}.
\]
The Taylor expansion\cite[cf.~Eqs.~(1.9) and (1.10)]{bornemann2017cue}
\[
 \frac{\tau}{\sin\tau}=1+\frac{\tau^2}{6}+\frac{7\tau^4}{360}+\frac{31\tau^6}{15120}+O(\tau^8)\qquad(\tau\to0)
\]
gives the expansion of Sec.~\ref{sec:expansions} with $h=N^{-2}$, $L=3$ and
\[
 \Delta k_1=\frac{\pi^2}{6}(\xi-\eta)^2k,\qquad
 \Delta k_2=\frac{7\pi^4}{360}(\xi-\eta)^4k,\qquad
 \Delta k_3=\frac{31\pi^6}{15120}(\xi-\eta)^6k.
\]
Since $(\xi-\eta)\,k(\xi,\eta)=C_{\mu\nu}\,\phi_\nu(\xi)\,\phi_\mu(\eta)$, each $\Delta k_j$ is a sum of products $\xi^k\phi_\nu(\xi)\,\eta^l\phi_\mu(\eta)$, and the pairings are moments. For instance,
\[
 d_1=\frac{\pi^2}{3}\bigl((U_{01})_{12}-(U_{01})_{21}\bigr),\qquad
 (U_{01})_{\mu\nu}=\int_J\phi_\mu(x)\,(S\,x\phi_\nu)(x)\,dx.
\]
Thus $d_1,d_2,d_3$ are written in Tracy--Widom auxiliaries, and by \eqref{eq:twlogdergen} so is $t_1=D_sF/F$. To find the $c_{jk}$, it remains to close the system of these auxiliaries under $D_s$ (Sec.~\ref{sec:linalg}).

As input we take the endpoint values and the moments in $d_1,d_2,d_3$,
\[
 (q_{20})_\nu,\qquad (U_{kl})_{11},\ (U_{kl})_{22}\ \ \bigl(kl\in\{00,02,11,13\}\bigr),\qquad (U_{kl})_{21}\ \ (k+l\in\{1,3,5\}).
\]
In the notation of Sec.~\ref{sec:airy}, the call reads

\medskip
\noindent\begin{minipage}{\linewidth}
\begin{center}\begin{varwidth}{\linewidth}
\begin{verbatim}
model(m=1, A=[[0, pi], [-pi, 0]], C=[[0, -1], [1, 0]], n=2)
system = closure(q20=s(2)*S*phi,
                 U00_11=phi[1].dagger()*P*S*phi[1],
                 U02_11=phi[1].dagger()*P*S*x^2*phi[1],
                 ...
                 U50_21=phi[2].dagger()*x^5*P*S*phi[1])
print(system)
\end{verbatim}
\end{varwidth}\end{center}
\end{minipage}
\medskip

It prints the closed system, $35$ auxiliaries with their derivatives $D_1$ and $D_2$:

\medskip
\noindent\begin{minipage}{\linewidth}
\begin{center}\begin{varwidth}{\linewidth}
\begin{verbatim}
auxiliaries: q10_1 q10_2 q20_1 q20_2 U00_11 ... U50_21
r(a1,a2) = (q10_1*q20_2 - q10_2*q20_1)/(a1 - a2)
D1 q20_1 = -r(a1,a2)*q10_1
D2 q20_1 = pi*q20_2 + r(a1,a2)*q10_1
D1 U00_11 = -q10_1^2
D2 U00_11 = q20_1^2
...
\end{verbatim}
\end{varwidth}\end{center}
\end{minipage}
\medskip

The new auxiliaries are $(q_{10})_\nu$ and $(U_{k0})_{\mu\nu}$ for $k=0,\ldots,4$, up to duality. In mathematical notation, the printed lines read
\[
\begin{aligned}
 D_1(q_{20})_1&=-r(a_1,a_2)\,(q_{10})_1, &\qquad D_2(q_{20})_1&=\pi(q_{20})_2+r(a_1,a_2)\,(q_{10})_1,\\
 D_1(U_{00})_{11}&=-(q_{10})_1^2, & D_2(U_{00})_{11}&=(q_{20})_1^2.
\end{aligned}
\]

We pass to $s$ by
\[
 a=(-s/2,s/2),\qquad D_s=\tfrac12(D_2-D_1),\qquad (q_{10})_1=-(q_{20})_1,\quad (q_{10})_2=(q_{20})_2,
\]
where the last two follow from the parity of $\phi_1$, $\phi_2$ and the symmetry of $J$. This leaves $33$ auxiliaries. The derivatives $D_s(q_{20})_1$, $D_s(q_{20})_2$ and $t_1$ lie in $\mathbb F(s)\bigl[(q_{20})_1,(q_{20})_2\bigr]$, hence so do all $t_k$. Since $d_j$ contains moments, which do not occur in any $t_k$, \eqref{eq:ansatz} has no solution.

The search for first integrals of Sec.~\ref{sec:relations} maps
\[
\begin{aligned}
 &\text{input:} && \text{the closed system, $33$ auxiliaries in $s$},\\
 &\text{output:} && 31\ \text{relations, among them}\ (U_{00})_{12}=0\ \text{and}\\
 &&& H_1=\pi(U_{00})_{11}+2(q_{20})_1^2(q_{20})_2^2-\tfrac{\pi s}2\bigl((q_{20})_1^2+(q_{20})_2^2\bigr)+(q_{20})_1(q_{20})_2,\\
 &&& H_2=\pi(U_{00})_{22}+2(q_{20})_1^2(q_{20})_2^2-\tfrac{\pi s}2\bigl((q_{20})_1^2+(q_{20})_2^2\bigr)-(q_{20})_1(q_{20})_2,\\
 &&& \ldots
\end{aligned}
\]

With $n_j=2j$, the reduced equations \eqref{eq:modsystem} have a unique solution for $j=1,2,3$, with $c_{j0}=c_{j1}=0$\,:
\[
\begin{aligned}
 G_1={}&-\frac{s^2}{12}F'',\\
 G_2={}&-\Bigl(\frac{\pi^2s^4}{360}+\frac{s^2}{720}\Bigr)F''-\frac{s^3}{360}F'''+\frac{s^4}{288}F^{(4)},\\
 G_3={}&-\Bigl(\frac{\pi^4s^6}{5670}+\frac{\pi^2s^4}{11340}-\frac{13s^2}{12960}\Bigr)F''-\Bigl(\frac{\pi^2s^5}{2835}-\frac{s^3}{11340}\Bigr)F'''\\
 &+\Bigl(\frac{\pi^2s^6}{4320}-\frac{107s^4}{181440}\Bigr)F^{(4)}+\frac{s^5}{4320}F^{(5)}-\frac{s^6}{10368}F^{(6)}.
\end{aligned}
\]
The first correction $G_1$ agrees with Ref.~\onlinecite[Eq.~(2.9)]{forrestershen2026bulk}. To our knowledge, $G_2$ and $G_3$ have not appeared before.

The $c_{jk}$ do not depend on $z$. Indeed, $m$, $A$ and $C$ do not depend on $z$, and neither do the constants of the relations: at the empty interval, all auxiliaries vanish except $(q_{20})_2=\sqrt{z/\pi}$, and the relations found do not depend on $(q_{20})_2$ there.

\begin{figure}[t]
\centering
\includegraphics{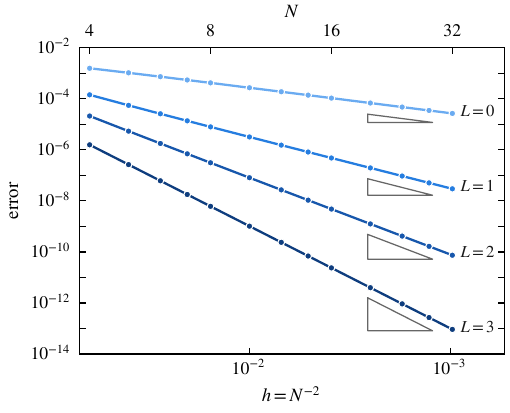}
\caption{CUE: the error $\bigl|F_N(s;z)-F(s;z)-\sum_{j=1}^{L}G_j(s;z)N^{-2j}\bigr|$ with $L=0,1,2,3$ correction terms, at $s=2$ and $z=1$, against $h=N^{-2}$. The triangles show the slope $L+1$ of the predicted decay $O(h^{L+1})$.}
\label{fig:cue}
\end{figure}

Figure~\ref{fig:cue} compares the corrections at $s=2$ and $z=1$ with $F_N(s;1)=\det(I_N-B)$,
\[
 B_{jk}=\frac{\sin\bigl(\pi(j-k)s/N\bigr)}{\pi(j-k)}\quad(j\ne k),\qquad B_{jj}=\frac{s}{N}\qquad(0\le j,k<N),
\]
with $F$ and its derivatives computed by Bornemann's Nystr\"om method\cite{bornemann2010,MR2895091} and Cauchy integrals,\cite{bornemann2011cauchy} all in 50-digit arithmetic.

\subsection{LUE at the hard edge}\label{sec:lue}

The eigenvalues of the LUE of size $N$ with parameter $\alpha>0$ form a determinantal point process on $\mathcal D=(0,\infty)$. In terms of the generalized Laguerre polynomials $L_N^{(\alpha)}$ of degree $N$, its kernel is\cite[Sec.~V~B, pp.~59--60]{tracy1994fredholm}
\[
 k_N^{\mathrm L}(\zeta,\zeta')=\frac{\Gamma(N+1)\,(\zeta\zeta')^{\alpha/2}e^{-(\zeta+\zeta')/2}}{\Gamma(N+\alpha)}\,
 \frac{L_N^{(\alpha)}(\zeta)L_N^{(\alpha-1)}(\zeta')-L_N^{(\alpha-1)}(\zeta)L_N^{(\alpha)}(\zeta')}{\zeta-\zeta'}.
\]
In the variables $\xi=4\nu\zeta$ and $\eta=4\nu\zeta'$ with $\nu:=N+\alpha/2$,\cite[Eq.~(5)]{bornemann2016hardedge} the kernel takes the integrable form
\[
 k_N(\xi,\eta):=\frac1{4\nu}\,k_N^{\mathrm L}\Bigl(\frac{\xi}{4\nu},\frac{\eta}{4\nu}\Bigr)=\frac{\phi^{(N)}(\xi)^{\mathsf T}C^{\mathsf T}\phi^{(N)}(\eta)}{\xi-\eta},
 \qquad
 C=\frac12\begin{pmatrix}0&-1\\ 1&0\end{pmatrix},
\]
with the vector of rescaled Laguerre polynomials
\[
 \phi^{(N)}(\xi):=c_N\,e^{-\xi/(8\nu)}\Bigl(\frac{\xi}{4}\Bigr)^{\alpha/2}\nu^{-\alpha}
 \begin{pmatrix}L_N^{(\alpha)}\\[2pt] 2\nu L_N^{(\alpha-1)}-\alpha L_N^{(\alpha)}\end{pmatrix}\!\Bigl(\frac{\xi}{4\nu}\Bigr),
 \qquad
 c_N:=\sqrt{\frac{\nu^{\alpha-1}\,\Gamma(N+1)}{\Gamma(N+\alpha)}}.
\]
As $N\to\infty$, we have $c_N\to1$, $e^{-\xi/(8\nu)}\to1$ and, by the Mehler--Heine asymptotics\cite[Thm.~8.1.3]{MR372517},
\[
 \Bigl(\frac{\xi}{4}\Bigr)^{\alpha/2}\nu^{-\alpha}L_N^{(\alpha)}\Bigl(\frac{\xi}{4\nu}\Bigr)\to J_\alpha(\sqrt\xi).
\]
Applied to $L_N^{(\alpha)}$ and $L_N^{(\alpha-1)}$, this gives, entry by entry,
\[
\begin{aligned}
 \phi^{(N)}(\xi)&\to\phi(\xi)=\begin{pmatrix}J_\alpha(\sqrt\xi)\\[2pt] \sqrt\xi\,J_{\alpha-1}(\sqrt\xi)-\alpha J_\alpha(\sqrt\xi)\end{pmatrix}=\begin{pmatrix}J_\alpha(\sqrt\xi)\\[2pt] \sqrt\xi\,J_\alpha'(\sqrt\xi)\end{pmatrix},\\[4pt]
 k_N(\xi,\eta)&\to k(\xi,\eta)=\frac{\phi(\xi)^{\mathsf T}C^{\mathsf T}\phi(\eta)}{\xi-\eta},
\end{aligned}
\]
where $k$ is the Bessel kernel.\cite[Sec.~III~C]{tracy1994fredholm}

Following Bornemann\cite[Eq.~(3)]{bornemann2016hardedge}, building on a classical expansion of Tricomi\cite[Eq.~(56)]{MR29451}, we expand $\phi^{(N)}$ in powers of $\nu^{-1}$, with leading term $\phi$,
\[
\begin{aligned}
 \phi^{(N)}(\xi)&=\bigl(I+\nu^{-1}\Lambda_1+\nu^{-2}\Lambda_2(\xi)+\cdots\bigr)\,\phi(\xi)=:\Lambda(\xi)\,\phi(\xi),\\[4pt]
 \Lambda_1&=\frac14\begin{pmatrix}\alpha&1\\ -\alpha^2&-\alpha\end{pmatrix},\\[4pt]
 \Lambda_2(\xi)&=\frac1{96}\begin{pmatrix}-2\xi&-\xi-2(\alpha-1)(\alpha-2)\\ \xi^2+\alpha^2\xi-2\alpha^2(\alpha-1)(\alpha-2)&2\xi\end{pmatrix},\qquad\ldots,
\end{aligned}
\]
with $2\times2$ matrices $\Lambda_j$ of polynomials, which the supplementary code computes from the series of the Laguerre polynomials. Inserting $\phi^{(N)}=\Lambda\phi$ into $k_N$ gives
\[
\begin{aligned}
 k_N(\xi,\eta)&=\frac{\phi(\xi)^{\mathsf T}\,\Theta(\xi,\eta)\,\phi(\eta)}{\xi-\eta},\\
 \Theta(\xi,\eta)&:=\Lambda(\xi)^{\mathsf T}C^{\mathsf T}\Lambda(\eta)=C^{\mathsf T}+\nu^{-2}\,\Theta_1(\xi,\eta)+\nu^{-4}\,\Theta_2(\xi,\eta)+\cdots,
\end{aligned}
\]
since the odd powers of $\nu^{-1}$ cancel. Here the leading term $C^{\mathsf T}$ gives $k$. The code checks that $\xi-\eta$ divides every entry of $\Theta_j$, and
\[
 k_N=k+\nu^{-2}\Delta k_1+\nu^{-4}\Delta k_2+\nu^{-6}\Delta k_3+O(\nu^{-8}),
 \qquad
 \Delta k_j(\xi,\eta)=\phi(\xi)^{\mathsf T}\,\frac{\Theta_j(\xi,\eta)}{\xi-\eta}\,\phi(\eta).
\]
Since $\Theta_j/(\xi-\eta)$ is a polynomial matrix, each correction has finite rank. This is the expansion of Sec.~\ref{sec:expansions} with $h=\nu^{-2}$ and $L=3$, in line with Ref.~\onlinecite[Eq.~(4.38) and Prop.~D.2]{forresterrahmanshen2026edge} and Ref.~\onlinecite[Eq.~(4.3)]{forresterrahmanshen2026hard}. For instance,
\[
 \Delta k_1(\xi,\eta)=-\frac1{192}\,\phi(\xi)^{\mathsf T}\begin{pmatrix}\alpha^2+\xi+\eta&2\\ 2&1\end{pmatrix}\phi(\eta),
\]
in agreement with Ref.~\onlinecite[Eq.~(4.14)]{forresterrahmanshen2026hard}.

The corrections enter the $d_j$ of Sec.~\ref{sec:expansions} only through their pairings. Since $\Theta_j/(\xi-\eta)$ has degree $1$, $2$ and $4$ for $j=1,2,3$, only moments $(U_{kl})_{\mu\nu}$ with $k+l\le4$ can occur. For instance,
\[
 d_1=\frac1{192}\bigl(\alpha^2(U_{00})_{11}+4(U_{00})_{12}+(U_{00})_{22}+2(U_{01})_{11}\bigr).
\]

Again, we close the system of these auxiliaries under $D_s$. We take $J=(0,s)$. The Bessel kernel is integrable with $\phi$ and $C$ as above and
\[
 m=x,\qquad
 A=\frac12\begin{pmatrix}0&1\\ \alpha^2-x&0\end{pmatrix},
\]
so $\mathbb F=\mathbb Q(\alpha)$ and $D_s=s\,d/ds$. For the closure we take both endpoint vectors and all moments up to the bound $k+l\leq 4$,
\[
 (q_{10})_\nu,\qquad (q_{20})_\nu,\qquad (U_{kl})_{\mu\nu}.
\]
In the notation of Sec.~\ref{sec:airy}, the call reads

\medskip
\noindent\begin{minipage}{\linewidth}
\begin{center}\begin{varwidth}{\linewidth}
\begin{verbatim}
model(m=x, A=[[0, 1/2], [(alpha^2 - x)/2, 0]],
      C=[[0, -1/2], [1/2, 0]], n=2)
system = closure(q10=s(1)*S*phi, q20=s(2)*S*phi,
                 U00_11=phi[1].dagger()*P*S*phi[1],
                 U00_12=phi[1].dagger()*P*S*phi[2],
                 ...
                 U04_22=phi[2].dagger()*P*S*x^4*phi[2])
print(system)
\end{verbatim}
\end{varwidth}\end{center}
\end{minipage}
\medskip

No new auxiliaries arise: the derivatives $D_1$ and $D_2$ of the input are polynomials in the input itself. It prints the $37$ auxiliaries with these derivatives:

\medskip
\noindent\begin{minipage}{\linewidth}
\begin{center}\begin{varwidth}{\linewidth}
\begin{verbatim}
auxiliaries: q10_1 q10_2 q20_1 q20_2 U00_11 U00_12 ... U04_22
r(a1,a2) = (q10_1*q20_2 - q10_2*q20_1)/(2*(a1 - a2))
D2 q20_1 = q20_2/2 + U00_11*q20_1/4 + a1*r(a1,a2)*q10_1
D2 q20_2 = (alpha^2 - a2 + U00_12)*q20_1/2 - U00_11*q20_2/4
           + a1*r(a1,a2)*q10_2
D2 U00_11 = a2*q20_1^2
...
\end{verbatim}
\end{varwidth}\end{center}
\end{minipage}
\medskip

In mathematical notation, the printed lines read
\[
\begin{aligned}
 D_2(q_{20})_1&=\tfrac12(q_{20})_2+\tfrac14(U_{00})_{11}(q_{20})_1+a_1\,r(a_1,a_2)\,(q_{10})_1,\\
 D_2(q_{20})_2&=\tfrac12\bigl(\alpha^2-a_2+(U_{00})_{12}\bigr)(q_{20})_1-\tfrac14(U_{00})_{11}(q_{20})_2+a_1\,r(a_1,a_2)\,(q_{10})_2,\\
 D_2(U_{00})_{11}&=a_2\,(q_{20})_1^2.
\end{aligned}
\]

We pass to $s$ by
\[
 a=(0,s),\qquad D_s=D_2.
\]
The terms from $a_1$ carry the factor $m(a_1)=a_1$ and vanish, which leaves $35$ auxiliaries.

The search of Sec.~\ref{sec:relations} maps
\begin{align*}
 &\text{input:} && \text{the closed system, $35$ auxiliaries in $s$},\\
 &\text{output:} && 33\ \text{relations, among them}\\
 &&& H_1=s(q_{20})_1^2-(U_{00})_{12}-\tfrac14(U_{00})_{11}^2-(U_{00})_{11},\\
 &&& H_2=(q_{20})_2^2-\bigl(\alpha^2-s+(U_{00})_{12}\bigr)(q_{20})_1^2+(U_{00})_{11}(q_{20})_1(q_{20})_2-(U_{00})_{11},\\
 &&& H_3=3(U_{00})_{22}+\alpha^2(U_{00})_{11}-4s(q_{20})_1(q_{20})_2-s(U_{00})_{11}+(U_{00})_{11}(U_{00})_{12}+4(U_{00})_{12},\\
 &&& \text{and, modulo } H_1,H_2,H_3,\\
 &&& H_4=6(U_{01})_{11}-4\alpha^2(U_{00})_{11}+4s(q_{20})_1(q_{20})_2-2s(U_{00})_{11}-(U_{00})_{11}(U_{00})_{12}-4(U_{00})_{12},\\
 &&& \ldots
\end{align*}
Here $H_1$ and $H_2$ correspond to the first integrals of Tracy and Widom.\cite[Eqs.~(2.19)--(2.20)]{tracywidom1994bessel}

\begin{figure}[t]
\centering
\includegraphics{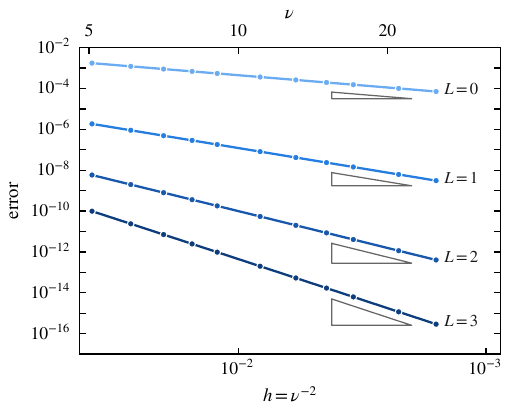}
\caption{LUE: the error $\bigl|F_N(s;z)-F(s;z)-\sum_{j=1}^{L}G_j(s;z)\nu^{-2j}\bigr|$ with $L=0,1,2,3$ correction terms, at $\alpha=15/7$, $s=6$ and $z=1$, against $h=\nu^{-2}$. The triangles show the slope $L+1$ of the predicted decay $O(h^{L+1})$.}
\label{fig:lue}
\end{figure}

With $n_j=2j$, \eqref{eq:modsystem} is solvable for $j=1,2,3$, with $c_{j0}=0$:
\[
\begin{aligned}
 G_1={}&-\frac{2\alpha^2+s-4}{48}\,D_sF-\frac1{12}\,D_s^2F,\\
 G_2={}&-\frac{72\alpha^4+(26s-480)\alpha^2+7s^2-96s+576}{23040}\,D_sF\\
 &+\frac{20\alpha^4+(20s-368)\alpha^2+5s^2-144s+1040}{23040}\,D_s^2F
 +\frac{10\alpha^2+5s-68}{2880}\,D_s^3F+\frac1{288}\,D_s^4F,
\end{aligned}
\]
and $G_3=\sum_{k=1}^6c_{3k}D_s^kF$ with
\begin{align*}
 c_{31}&=-\frac1{11612160}\bigl(4320\alpha^6+(1474s-60480)\alpha^4+(423s^2-15264s+241920)\alpha^2\\*
 &\hspace{6em}+83s^3-2500s^2+34560s-230400\bigr),\\
 c_{32}&=\frac1{23224320}\bigl(3024\alpha^6+(2604s-78048)\alpha^4+(840s^2-39880s+548352)\alpha^2\\*
 &\hspace{6em}+147s^3-7708s^2+142272s-1016064\bigr),\\
 c_{33}&=-\frac1{23224320}\bigl(280\alpha^6+(420s-19824)\alpha^4+(210s^2-14280s+246432)\alpha^2\\*
 &\hspace{6em}+35s^3-3192s^2+85808s-776384\bigr),\\
 c_{34}&=-\frac{140\alpha^4+(140s-3920)\alpha^2+35s^2-1680s+21488}{1935360},\\
 c_{35}&=-\frac{10\alpha^2+5s-116}{69120},\qquad c_{36}=-\frac1{10368}.
\end{align*}
As for the CUE, the $c_{jk}$ do not depend on $z$, since all auxiliaries vanish at the empty interval.

The first correction $G_1$ agrees with
Ref.~\onlinecite[Eq.~(4.39)]{forresterrahmanshen2026edge}.
For $z=1$, re-expanding the leading term at $s=(\nu/N)t$
recovers the $N^{-1}$ term in
Ref.~\onlinecite[Eq.~(2.19)]{liu2026edgeworthexpansionsextremeeigenvalue}.
At the hard edge, Ref.~\onlinecite[Eq.~(4.43)]{forresterrahmanshen2026hard} gives a second correction of this form only for the Jacobi unitary ensemble. To our knowledge, $G_2$ and $G_3$ have not appeared before.

Figure~\ref{fig:lue} compares the corrections at $\alpha=15/7$, $s=6$ and $z=1$ with $F_N$, using Bornemann's Nystr\"om method\cite{bornemann2010,MR2895091} with Gauss--Jacobi quadrature for both $F_N$ and $F$, and Cauchy integrals\cite{bornemann2011cauchy} for the derivatives of $F$, all in 50-digit arithmetic.

\begin{acknowledgments}

\emph{AI Methodology:} We used the AI tools Claude (Anthropic) and Codex (OpenAI) to generate parts of the supplementary code and to help with proofreading.

The authors thank Sampad Lahiry for his valuable input on a draft of this paper. 

The second author thanks the organizers of the MATRIX program ``Log-gases in Caeli Australi,'' held in Creswick, Victoria, Australia, during the first half of August 2025, for inviting him to present a lecture that has become the nucleus of this work. Discussions with Nick Witte on that occasion were very helpful. He also thanks François Lemaire for providing the Maple code implementing the algorithm of Ref.~\onlinecite{boulierlemaire2015}. For the purposes of this paper, however, the simpler approach of Sec.~\ref{sec:relations}, implemented in the supplementary material, is sufficient to find the first integrals.
\end{acknowledgments}

\appendix
\section{Direct computation of the Painlevé representation in Jimbo--Miwa--Okamoto form}\label{app:painleve}

Given the logarithmic derivative
\[
\sigma = \pm F'/F\quad\text{or}\quad\sigma = \pm sF'/F,
\]
where the choice follows the conventions in the literature, we seek an algebraic differential equation for $\sigma$. We prescribe bounds on the derivative order and total polynomial degree. Following the Painlevé classification of
Cosgrove and Scoufis\cite{MR1194166} for equations of second order and second degree in the highest derivative, we choose a general degree at most three: the ansatz is 
\[
 \sum_{e_0+e_1+e_2\le3}\beta_e\,
 \sigma^{e_0}(\sigma')^{e_1}(\sigma'')^{e_2}=0,
 \qquad \beta_e\in\mathbb F(s),\qquad (\beta_e)_e\ne0.
\]
We find its coefficients by the linear algebra over rational functions of Sec.~\ref{sec:linalg}:
\begin{itemize}
 \item[(a)] Close the system of Tracy--Widom auxiliaries (Sec.~\ref{sec:closure}) and express $\sigma$ and its derivatives as polynomials in them, with $D_sF/F$ from \eqref{eq:twlogdergen}.
 \item[(b)] Find relations as first integrals, substitute the expressions into the ansatz and reduce modulo the relations.
 \item[(c)] Compare coefficients of the auxiliary monomials. This gives a homogeneous linear system for the unknown $\beta_e$. Any nonzero solution yields a differential equation for $\sigma$.
\end{itemize}
The supplementary routine \texttt{polynomial\_ode} takes $\sigma$, the kernel data and the search bounds, and runs these steps internally.

As examples, take the Airy kernel of Sec.~\ref{sec:airy} and the kernels of Sec.~\ref{sec:applications}, with the intervals
\[
 J=(s,\infty)\quad(\text{GUE}),\qquad
 J=(-s/2,s/2)\quad(\text{CUE}),\qquad
 J=(0,s)\quad(\text{LUE}).
\]
In each case $J=(a_1,a_2)$, so $\epsilon_1=-1$ and $\epsilon_2=+1$. Since $D_i=m(a_i)\,\partial_{a_i}$, \eqref{eq:twlogdergen} and the chain rule give
\[
 \frac{F'}{F}=-\sum_{i=1}^{2}\epsilon_i\,a_i'(s)\,(SK)(a_i,a_i)
 =\begin{cases}
 \phantom{-}(SK)(s,s) & (\text{GUE}),\\
 -(SK)(s/2,s/2) & (\text{CUE}),\\
 -(SK)(s,s) & (\text{LUE}),
 \end{cases}
\]
where fixed endpoints have $a_i'=0$ and, for the CUE, both endpoints contribute equally by symmetry. As $\sigma$, we take
\[
 \sigma:=F'/F\quad(\text{GUE}),\qquad
 \sigma:=-sF'/F\quad(\text{CUE and LUE}).
\]
In the listing below, we specify $m$, $A$, $C$, $n$ and the endpoints as functions of $s$. For the GUE, the interval empties as $s\to\infty$, where $\phi$ vanishes, so we pass $\phi(\infty)=0$ as the values at the empty interval. With $F$ represented formally, we call the same routine in all three cases, in a Sage session:

\medskip
\noindent\begin{minipage}{\linewidth}
\begin{center}\begin{varwidth}{\linewidth}
\begin{verbatim}
from sage.all import diff, var, oo
import twclosure as tw
s = tw.s
pi, alpha = var('pi alpha')

airy = tw.model(m=1, A=[[0, 1], [tw.x, 0]],
            C=[[0, -1], [1, 0]], n=2,
            endpoints=(s, oo), at_empty=(0, 0))
F = airy.F(s)
sigma = diff(F, s) / F
print(tw.polynomial_ode(sigma, model=airy, order=2, degree=3))
\end{verbatim}
\end{varwidth}\end{center}
\end{minipage}

\noindent\begin{minipage}{\linewidth}
\begin{center}\begin{varwidth}{\linewidth}
\begin{verbatim}
cue = tw.model(m=1, A=[[0, pi], [-pi, 0]],
            C=[[0, -1], [1, 0]], n=2,
            endpoints=(-s/2, s/2), parity=(-1, 1))
F = cue.F(s)
sigma = -s * diff(F, s) / F
print(tw.polynomial_ode(sigma, model=cue, order=2, degree=3))

lue = tw.model(m=tw.x, A=[[0, 1/2], [(alpha^2-tw.x)/2, 0]],
            C=[[0, -1/2], [1/2, 0]], n=2,
            endpoints=(0, s))
F = lue.F(s)
sigma = -s * diff(F, s) / F
print(tw.polynomial_ode(sigma, model=lue, order=2, degree=3))
\end{verbatim}
\end{varwidth}\end{center}
\end{minipage}
\medskip

All three calls stop at order two and degree three, where the solution is unique up to a factor in~$\mathbb F(s)$. For the Airy kernel, the closure gives the auxiliaries $q,p,u_0,v_0$ of Tracy and Widom (Sec.~\ref{sec:airy}), and the routine finds the first integrals
\[
 2v_0=u_0^2-q^2,\qquad u_0=p^2-sq^2-2u_0pq+2v_0q^2 .
\]
By \eqref{eq:twlogder}, the second gives the identity $\sigma=u_0$. After the parity reduction of Sec.~\ref{sec:cue}, the CUE needs no first integrals. The LUE needs $H_1,H_2$ of Sec.~\ref{sec:lue}. In mathematical notation, the outputs are the following rescaled versions of the Jimbo--Miwa--Okamoto forms\cite{MR625446,MR596006} of the Painlevé equations:
\begin{align*}
 (\sigma'')^2+4\sigma'\bigl((\sigma')^2-s\sigma'+\sigma\bigr)&=0
 \qquad(\text{GUE, Painlev\'e~II}),\\*[2mm]
 (s\sigma'')^2+4(s\sigma'-\sigma)
 \bigl(\pi^2(s\sigma'-\sigma)-(\sigma')^2\bigr)&=0
 \qquad(\text{CUE, Painlev\'e~V}),\\*[2mm]
 (s\sigma'')^2-\alpha^2(\sigma')^2
 -(s\sigma'-\sigma)\sigma'(4\sigma'-1)&=0
 \qquad(\text{LUE, Painlev\'e~III$'$}).
\end{align*}
Thus the closed system and the relations directly yield the classical Painlev\'e representations\cite{MR573370,MR1253763,tracywidom1994bessel,tracy1994airy}.

\bibliography{paper}

\end{document}